\documentclass[11pt,letterpaper]{article}
\usepackage[T1]{fontenc}
\usepackage{lmodern}
\usepackage[letterpaper,left=1.02in,right=1.02in,top=0.84in,bottom=0.88in]{geometry}
\usepackage{amsmath,amssymb,booktabs,tabularx,graphicx,caption,float,placeins,etoolbox}
\usepackage[numbers,sort&compress]{natbib}
\usepackage{xcolor,xurl}
\usepackage[hyperfootnotes=false]{hyperref}
\definecolor{linkink}{HTML}{204D64}
\hypersetup{colorlinks=true,linkcolor=linkink,citecolor=linkink,urlcolor=linkink,
 pdftitle={Can Area and Delay Feedback Improve Four-Run Logic Synthesis?},
 pdfauthor={Zixin Jia, Chengzhu Zhang},
 pdfsubject={Budgeted recipe selection for technology-mapped logic synthesis}}
\newcommand{\doi}[1]{\href{https://doi.org/#1}{doi: \nolinkurl{#1}}}
\AtBeginEnvironment{thebibliography}{\raggedright\interlinepenalty=10000}
\newcommand{\pkg}[1]{\texttt{#1}}
\newcommand{\artifacturl}{} 
\title{\bfseries Can Area and Delay Feedback Improve\\ Four-Run Logic Synthesis?}
\author{Zixin Jia\textsuperscript{1,*}, Chengzhu Zhang\textsuperscript{2,*}\\[3pt]
  \small \textsuperscript{1}Peking University \enspace
         \textsuperscript{2}Central University of Finance and Economics\\[2pt]
  \small Corresponding author: \href{mailto:chase.z.zhang@gmail.com}{chase.z.zhang@gmail.com}}
\makeatletter
\renewcommand{\@maketitle}{%
  \begingroup\centering
  {\LARGE \@title\par}\vspace{9pt}
  {\large\begin{tabular}{c}\@author\end{tabular}\par}\vspace{4pt}
  {\normalsize \@date\par}
  \endgroup\vspace{5pt}}
\makeatother
\date{27 November 2026}

\begin{document}
\maketitle
\begingroup
\renewcommand{\thefootnote}{*}
\footnotetext{Zixin Jia and Chengzhu Zhang contributed equally and share first authorship.}
\endgroup
\begin{abstract}
A designer with four synthesis attempts can commit to four recipes in advance or use the first two outcomes to choose the last two. We tested both strategies on mapped area--delay product (ADP). We fitted the policies on 19 OpenABC-D circuits and evaluated them on 23 circuits from 12 held-out groups. Relative to a fixed portfolio, the mean ADP gain from using separate area and delay changes was $-6.77\%$ (97.5\% paired interval $[-18.47,+4.94]\%$). Relative to a policy using only the change in ADP, the gain was $-0.81\%$ ($[-2.40,+0.78]\%$). Both intervals were inconclusive under the prespecified $\pm1\%$ decision rule. For the second comparison, the upper bound excludes a 1\% mean benefit under the group-level assumptions, while the lower bound permits a practical loss. The extra coordinate changed the final recipe pair on eight circuits and improved the winner on one of them. The fixed portfolio had the smallest observed mean gap to the best of 1,500 archived recipes (45.60\%). On four external circuits, all 100 attempts passed equivalence checking. Both adaptive policies retained a winner from their first pair on every circuit. Each live timing describes one invocation per setting on a shared WSL2 host.
\end{abstract}

\section{Introduction}
\begin{figure}[H]
\centering
\includegraphics[width=.93\linewidth]{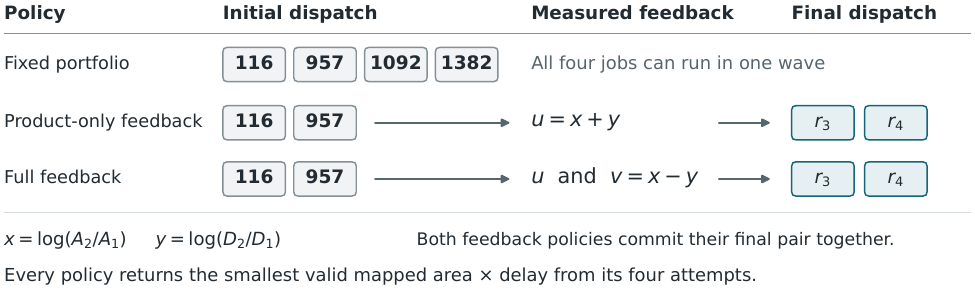}
\caption{All three policies try recipes 116 and 957 and retain the best result from four attempts. Each adaptive policy uses the first pair to commit to its final two recipes together.}
\label{fig:policy}
\end{figure}

Logic synthesis offers many ways to implement the same Boolean function. A recipe specifies a sequence of transformations to apply before technology mapping. Here a four-attempt budget buys four separately synthesized implementations of the same input circuit. The designer keeps the one with the smallest mapped ADP. With four workers, a fixed policy can launch all four recipes at once. An adaptive policy can use measurements from the first pair to choose the second pair, at the cost of waiting for those measurements (Figure~\ref{fig:policy}).

A 10\% drop in area at constant delay and a 10\% drop in delay at constant area give the same ADP change. They could favor different continuations. The product-only control still adapts from the same measurements, so comparing it with full feedback tests the value of the extra information for this selector.

The training-only diagnostic search and the ordinary quality-first rule both chose recipe 957 after anchor 116, so their adaptive policies coincided for every response. Before inspecting held-out outcomes, we retained full feedback versus fixed as a primary comparison and designated full versus product-only as the second co-primary. The frozen protocol records this change.

\section{Related work}
OpenABC-D supplies circuit graphs, transformation recipes and measured synthesis outcomes~\citep{openabcd,openabcdData}. Wang et al.\ learned common operation sequences that transferred to unseen circuits~\citep{rethinking}. ReLS embeds input graphs, retrieves and reranks recipes from similar designs, and uses them to initialize further optimization~\citep{rels}. Hydra offers a precedent from SAT for building a portfolio by seeking configurations with complementary strengths~\citep{hydra}. These studies motivate a strong fixed portfolio and a separate structure-only control.

Target measurements already guide logic synthesis in Bulls-Eye, which selects target evaluations to fine-tune a pretrained quality predictor, and BOiLS, which uses evaluated sequences to guide Bayesian search~\citep{bullseye,boils}. In AutoML, OBOE runs fast, informative configurations on a new dataset to estimate its latent performance profile~\citep{oboe}. Our experiment prices the opportunity to adapt against two complementary fixed recipes. A second comparison holds both paid probes, the retrieval procedure and the selection budget constant, and measures the incremental value of retaining how ADP divides between area and delay. Both comparisons use the best measured implementation after exactly four attempts.

\section{Archive and selection policies}
\subsection{Circuit bank and information available at evaluation}
We use version~1 of OpenABC-D, Zenodo record 6399454~\citep{openabcdData}. The \pkg{synthesisStatistics.pickle} member contains 42 circuit rows with positive mapped area and delay measurements for each of 1,500 recipe IDs. The OpenABC-D overview describes 29 designs~\citep{openabcd}. All counts here refer to the 63,000 pairs in this particular release member. Each ID specifies an ordered sequence of 20 ABC transformations drawn from the reference scripts~\citep{openabcSource}. A legal attempt applies a distinct recipe to the same original circuit. Write $A_{ir}$ and $D_{ir}$ for the mapped area and delay of recipe $r$ on design $i$, and $Q_{ir}=A_{ir}D_{ir}$. Smaller $Q$ is better.

An exploratory transfer check on \pkg{aes} and \pkg{i2c} motivated grouping before splitting. Transferring each circuit's four best recipes to the other left gaps of 26.70\% on \pkg{i2c} and 96.83\% on \pkg{aes}, relative to each target's library minimum. Both groups stayed in training. We assigned related variants to groups and used a deterministic hash ordering of the other group IDs to select the test bank (Appendix~\ref{app:split}). Training used 19 designs in 11 groups. Evaluation used 23 designs in 12 disjoint groups. The evaluator held the complete test rows and computed the library minima after the target's traces were complete. A policy accessed target outcomes through its charged lookups. Structural retrieval also used the initial graph features.

\subsection{Learning the common prefix and the fixed portfolio}
For each training design, we ranked recipes by $Q$, assigning midranks to ties. We averaged within groups and then over groups so that multiple versions of a circuit could not dominate the choice. The recipe with the smallest mean rank became the anchor $a$. Define the normalized training cost $Y_{ir}=Q_{ir}/Q_{ia}$. If the portfolio already contains the prefix $S$, its greedy addition is
\begin{equation}
 r^*(S)=\arg\min_{r\notin S}\sum_i w_i\min\!\left\{\min_{s\in S}Y_{is},\,Y_{ir}\right\},
 \qquad w_i=\frac{1}{G\,n_{g(i)}} .
 \label{eq:greedy}
\end{equation}
Here $G$ is the number of training groups and $n_{g(i)}$ is the number of designs in design $i$'s group. On each design, adding a recipe can only improve or preserve the incumbent. A recipe gives zero incremental reduction on designs where the prefix already does as well. This is why a recipe with a modest individual rank can be a good portfolio addition. Ties in recipe score go to the lower integer ID. The ordinary second recipe is $q=r^*(\{a\})$. Two more greedy additions on all training designs define the fixed portfolio.

To search for a diagnostic second recipe, we constructed eight candidate \emph{rules}. The first chooses $q$. Each subsequent position adds the unused non-anchor recipe farthest from its nearest shortlisted recipe, using group-weighted squared distances between training profiles of log area and log delay ratios to $a$. In each leave-one-training-group-out fold we recomputed the anchor and the shortlist on the other ten groups. For each position we replayed the full-feedback policy on the omitted group and scored the resulting best four-run ADP divided by its anchor ADP. We averaged over designs within each omitted group and over the 11 folds, choosing the earliest position on a tie. Thus a position was validated across folds even when its recipe ID changed.

Position one achieved the lowest mean validation ratio, 0.88348, followed by 0.89930 for the next best position. On refitting to all training groups, $a=116$ and both second-recipe rules chose $q=957$. The fixed continuation was 1092 followed by 1382. We fixed the diagnostic rule and both primary comparisons before examining held-out area and delay outcomes.

\subsection{Using the first two measurements}
Let $x=\log(A_{iq}/A_{ia})$ and $y=\log(D_{iq}/D_{ia})$ be the response to the second recipe relative to the first. Define
\begin{equation}
 u=x+y=\log(Q_{iq}/Q_{ia}),\qquad v=x-y .
 \label{eq:signals}
\end{equation}
\begin{figure}[H]
\centering
\includegraphics[width=0.55\linewidth]{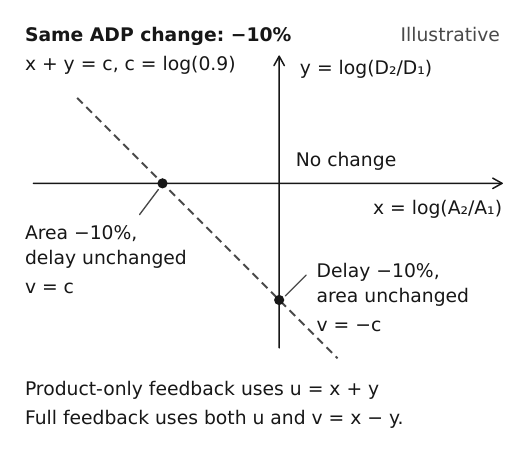}
\caption{Two illustrative responses with the same 10\% decrease in ADP have the same $u$ and opposite values of $v$.}
\label{fig:adp-feedback}
\end{figure}
Product-only feedback retrieves training designs using $u$. Full feedback uses $(u,v)$, which recover $x=(u+v)/2$ and $y=(u-v)/2$. The second coordinate comes from the same two measurements, at no additional attempt cost (Figure~\ref{fig:adp-feedback}). Each coordinate difference is divided by its group-weighted training population standard deviation (floor $10^{-8}$). The selector orders training designs by squared Euclidean distance from the observed target, breaking ties by group ID, then design ID. It takes the closest design from each of the first three distinct groups and applies Eq.~\eqref{eq:greedy} twice with equal weights on the three representatives, starting from the shared prefix. Both final recipe IDs are committed before observing the third outcome. All policies retain the smallest measured $Q$ among their four attempts, choosing the earliest recipe in logical order on a tie.

Four secondary controls characterize the difficulty of the budget. \emph{TopK} uses the four best individual training mean ranks. \emph{Structure-only retrieval} uses five initial graph counts to retrieve three training groups and selects a complementary continuation. An \emph{OBOE-inspired low-rank selector} estimates the target's response to untried recipes after two measurements. \emph{Random search} uses the common anchor and three uniformly sampled distinct remaining IDs. Appendix~\ref{app:controls} gives the exact features, model and seeds. Counting eight deterministic labels (including two aliases) and 32 random replicates, replay logged $23\times(8+32)\times4=3{,}680$ charged calls. The seven distinct policies are the three principal policies and these four controls.

\section{Evaluation}
\subsection{Paired effects and uncertainty}
For a policy $\pi$, let $V_i^\pi(b)$ be the best valid product it has observed on design $i$ after $b$ calls. For each comparator $C$ (fixed or product-only), the circuit gain and primary estimate are
\begin{equation}
 g_i(C)=100\!\left(1-\frac{V_i^{\mathrm{full}}(4)}{V_i^C(4)}\right),
 \qquad
 \widehat g(C)=\frac{1}{12}\sum_{h=1}^{12}\frac{1}{n_h}\sum_{i\in h} g_i(C).
 \label{eq:effect}
\end{equation}
A positive gain means that full feedback returned a smaller ADP. Equation~\eqref{eq:effect} first computes each circuit's percentage against its own comparator, then averages within groups and weights groups equally. The means summarize this particular bank. For an approximate extension to comparable groups, we use two-sided 97.5\% paired $t$ intervals across the 12 group means with half-width $t_{0.9875,11}s_C/\sqrt{12}$, where $t_{0.9875,11}=2.59309$ and $s_C$ is the sample standard deviation of the group means. This gives at least 95\% joint nominal coverage by Bonferroni under the individual interval assumptions. The interpretation conditions on the fitted selector and assumes approximately independent, representative groups and a sufficiently regular sampling distribution. Recipe lookups and random replicates contribute no additional inferential units.

We chose one percentage point of relative ADP gain as the practical margin for this study. It specifies the improvement we sought to distinguish and carries no assumed pricing of area or delay. A lower endpoint above $+1\%$ supports a practical gain and an upper endpoint below $-1\%$ supports a practical loss. An entire interval within $[-1,+1]\%$ supports a practical tie. Other outcomes are inconclusive under this decision rule. We require both primary lower endpoints to exceed $+1\%$ to claim a practical benefit from adaptation over fixed and from separate area and delay measurements over the product alone. Prespecified sensitivity checks resample whole groups and omit one group at a time.

For secondary comparisons we measure the \emph{oracle gap} at calls $b=1,\dots,4$. For each design this is $100[V_i^\pi(b)/\min_r Q_{ir}-1]$, averaged over circuits within groups and then across groups. The minimum ranges over the 1,500 recorded recipes. Its denominator differs from the observed comparator in Eq.~\eqref{eq:effect}. The random curves average all 32 replicates per design. Call index refers to the frozen query ordering even if several jobs could run simultaneously.

\section{Archive results}
\subsection{Primary comparisons}
Both co-primary comparisons were inconclusive at the prespecified $\pm1\%$ margin (Table~\ref{tab:primary}). The interval against fixed spans practically meaningful gains and losses. Against product-only, the upper endpoint of $+0.78\%$ excludes a mean gain of 1\% or more from adding $v$ under the group-level interval assumptions. The lower endpoint of $-2.40\%$ allows a practically meaningful loss.

\begin{table}[htbp]
\caption{Co-primary relative ADP gains after four attempts. Each estimate gives the 12 held-out groups equal weight after averaging within group (23 circuits). Positive values favor full feedback. Both practical decisions use the prespecified $\pm1\%$ margin.}
\label{tab:primary}\centering\small\begin{tabular}{@{}lrrl@{}}
\toprule
Comparator & Mean gain (\%) & 97.5\% CI (\%) & Decision\\
\midrule
Fixed portfolio & $-6.77$ & $[-18.47,+4.94]$ & Inconclusive\\
Product-only feedback & $-0.81$ & $[-2.40,+0.78]$ & Inconclusive\\
\bottomrule
\end{tabular}

\end{table}

\begin{figure}[!htbp]
\centering\includegraphics[width=.95\linewidth]{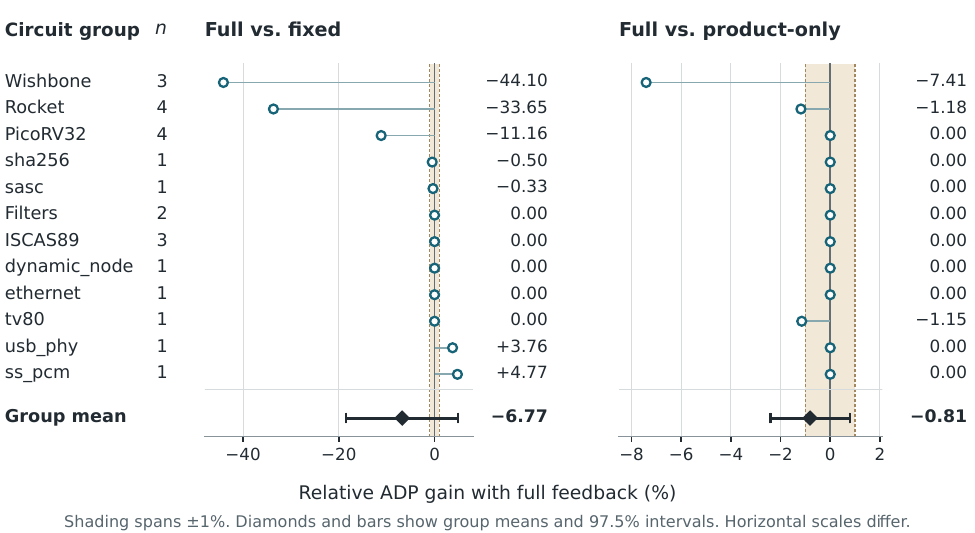}
\caption{Paired gains by held-out group. Diamonds and bars show the equally weighted means and 97.5\% paired $t$ intervals. Shading spans the $\pm1\%$ practical margin. Horizontal scales differ.}
\label{fig:groups}
\end{figure}

Five of 12 group effects were exactly zero against fixed, compared with nine of 12 against product-only (Figure~\ref{fig:groups}). Wishbone illustrates the concentration of the fixed contrast. Its $-44.10\%$ mean comprised $-110.07\%$ on \pkg{xbar}, $-22.24\%$ on \pkg{wb\_conmax} and zero on \pkg{wb\_dma}. On \pkg{xbar}, full feedback returned an ADP about 2.10 times the fixed portfolio's ADP. Across the 12 group means, the standard deviation was 15.64 percentage points against fixed and 2.13 against product-only. This spread accounts for the different widths of the two $t$ intervals, each with 11 degrees of freedom. Every one-group omission left both point estimates negative (Appendix~\ref{app:sens}).

\FloatBarrier
\subsection{The four-attempt budget and the archive oracle}
\begin{figure}[H]
\centering\includegraphics[width=.94\linewidth]{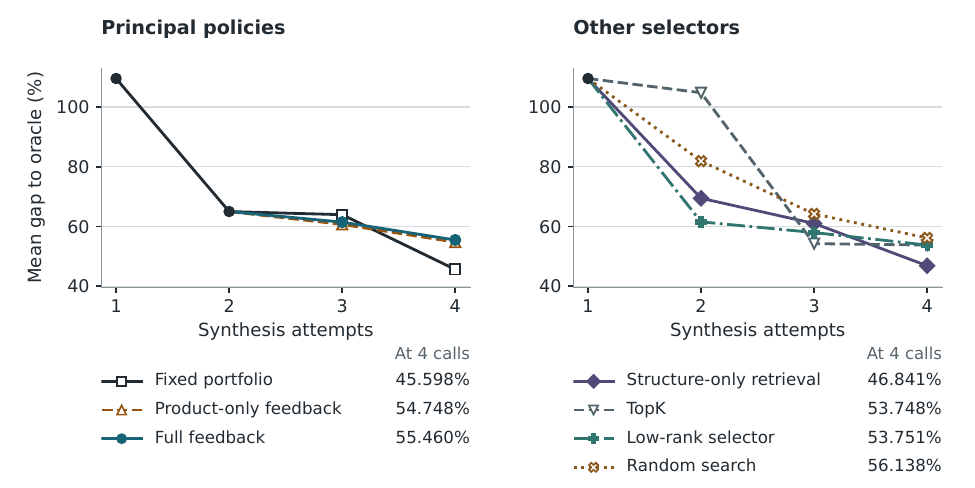}
\caption{Group-weighted mean gap to the best of 1,500 recipes. Random search averages 32 replicates per circuit. Curves follow logical call order, including within a parallel wave.}
\label{fig:gaps}
\end{figure}

The shared prefix left a mean oracle gap of 64.99\%. At the third logical call, full feedback was closer to the oracle than fixed (61.44\% versus 63.94\%). After four calls fixed had the smallest observed gap (45.60\%), followed by structure-only retrieval (46.84\%). Product-only and full feedback finished at 54.75\% and 55.46\% (Figure~\ref{fig:gaps} and Appendix Table~\ref{tab:curves}).

A descriptive analysis added after evaluation (Table~\ref{tab:prefix}) shows how much the last two slots improved on the best result already available. Fixed and product-only feedback improved on the prefix equally often, but fixed achieved the larger average reduction. In the recorded order, fixed recipe 1382 improved on the best of the first three on eight circuits. The fourth recipe improved that incumbent on four circuits for each adaptive policy.

\begin{table}[htbp]
\caption{Descriptive analysis of the last two slots, added after evaluation. Counts are over 23 designs. The last column averages $100[1-V_i(4)/V_i(2)]$ first within groups and then across the 12 groups. The three policies share the same $V_i(2)$ on each design.}
\label{tab:prefix}\centering\small\begin{tabular}{@{}lrrr@{}}
\toprule
Policy & Improved & Retained & Mean reduction (\%)\\
\midrule
Fixed portfolio & 10 & 13 & 7.00\\
Product-only feedback & 10 & 13 & 4.41\\
Full feedback & 8 & 15 & 3.75\\
\bottomrule
\end{tabular}

\end{table}

\FloatBarrier
\subsection{When a different continuation changes the winner}
\begin{figure}[!htbp]
\centering
\includegraphics[width=0.55\linewidth]{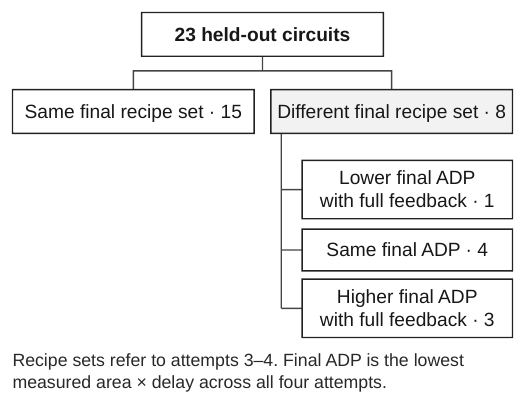}
\caption{Circuit-level comparison of full and product-only feedback across the 23 held-out circuits.}
\label{fig:feedback-count-tree}
\end{figure}

Full and product-only feedback chose different \emph{sets} of final recipes on eight of 23 circuits. Full finished better on one, tied on four and finished worse on three. The prefix winner survived on three of the four ties. On \pkg{usb\_phy}, both continuations included recipe 1399, which beat the prefix and gave both policies the same final ADP despite their other choices differing (Figure~\ref{fig:feedback-count-tree}).

In a descriptive breakdown added after evaluation, recipe 1382 won the fixed portfolio on both \pkg{xbar} and \pkg{Rocket\_full}. Both adaptive policies omitted it on both circuits. With equal weight per group, \pkg{xbar} contributed $-3.06$ percentage points and \pkg{Rocket\_full} contributed $-2.32$ to the full-versus-fixed estimate, together accounting for $-5.38$ points of the $-6.77\%$ mean gain.

For the separate full-versus-product comparison, the frozen example rule selects the groups with the largest and smallest full-versus-product mean gains and takes the circuit closest to each group mean, breaking ties by ascending group or circuit ID. The largest mean was zero, shared by nine groups. The rule picked Filters and \pkg{fir}, where both feedback policies chose the same continuation and prefix recipe 957 won. The smallest mean was $-7.41\%$ in Wishbone. Its selected circuit, \pkg{wb\_dma}, tied because recipe 116 beat both continuations (Table~\ref{tab:traces}). The entire nonzero contribution to the Wishbone mean came from \pkg{wb\_conmax}, where product-only found a better result with recipe 1092 and full retained the prefix winner. Full's gain on that circuit was $-22.24\%$.

\begin{table}[!htbp]
\caption{Prespecified example traces. Each winner minimizes measured ADP over the four attempts. Area and delay are in archive units. Group gains refer to full versus product-only feedback.}
\label{tab:traces}\centering\small\begin{tabular}{@{}lrrrrrrr@{}}
\toprule
Policy & Calls 1--2 & Call 3 & Call 4 & Winner & Area & Delay & ADP/$10^6$\\
\midrule
\multicolumn{8}{@{}l}{Filters (\pkg{fir}), group gain 0.00\%}\\
Fixed portfolio & 116, 957 & 1092 & 1382 & 957 & 3565.73 & 1066.47 & 3.802744\\
Product-only feedback & 116, 957 & 1382 & 1413 & 957 & 3565.73 & 1066.47 & 3.802744\\
Full feedback & 116, 957 & 1382 & 1413 & 957 & 3565.73 & 1066.47 & 3.802744\\
\addlinespace
\multicolumn{8}{@{}l}{Wishbone (\pkg{wb\_dma}), group gain $-7.41\%$}\\
Fixed portfolio & 116, 957 & 1092 & 1382 & 116 & 2436.56 & 1631.86 & 3.976125\\
Product-only feedback & 116, 957 & 1092 & 1399 & 116 & 2436.56 & 1631.86 & 3.976125\\
Full feedback & 116, 957 & 1242 & 293 & 116 & 2436.56 & 1631.86 & 3.976125\\
\bottomrule
\end{tabular}

\end{table}

\FloatBarrier
\section{Live synthesis check}
\subsection{Execution and validity}
We ran a separate Berkeley ABC synthesis flow on EPFL combinational benchmarks~\citep{epfl,abc}, using the Nangate45 typical-corner Liberty file~\citep{nangate}. A development preflight applied recipes 0, 749 and 1499 to \pkg{ctrl} and \pkg{voter}. All six mapped implementations passed equivalence checking. The slowest attempt took 3.421\,s. This admitted the full prespecified bank of \pkg{arbiter}, \pkg{bar}, \pkg{priority} and \pkg{router}. The input duplicate and count-signature screen raised no flags. Appendix~\ref{app:run} gives the throughput rule and revisions.

Each attempt started a fresh ABC process on the original AND-inverter graph (AIG), ran the recipe, mapped with the cell library and recorded printed area and delay. We structurally hashed and exported the mapped result as an AIG and checked combinational equivalence with I/O matched by order. A successful process, finite positive metrics and an explicit equivalence pass were required for validity. A failure consumed its slot. If either prefix result was invalid, the adaptive policy used the fixed continuation for that prefix. A run with no valid result yielded no implementation. Feasibility counts all attempts. Paired timing uses completed invocations on both sides, and paired quality requires a valid winner on both sides.

We measured each principal policy once per circuit with one worker and once with four. With four workers, fixed dispatched four attempts in one wave, while the adaptive policies waited for both prefix results before starting the second wave. The one-call expert \pkg{resyn2} reference ran once per circuit with one worker. We disabled result reuse, allowed normal operating-system file caching and used a deterministic per-circuit ordering. Policy wall time includes dispatch, synthesis, verification and selection of the winner. Total CPU time sums ABC core-seconds across attempts and adds orchestration CPU time. Both exclude the shared fit. The protocol called for isolated workers. The execution pinned WSL2 processes to four distinct cores of a Ryzen 7 6800H on a shared Windows host.

\subsection{Equivalence, delivered quality and recorded times}
The external run completed 28 policy invocations across four circuits. All 100 attempts passed combinational equivalence checking. Across policies and worker settings they covered 29 distinct circuit--recipe pairs, including \pkg{resyn2} on each of the four circuits. Each four-attempt policy reproduced its choices and area and delay measurements at both worker counts. Full and product-only returned identical final ADPs on all four circuits. Both adaptive policies kept a winner from the first two attempts on every circuit. Even on \pkg{router}, where the adaptive policies chose different final pairs, neither improved on recipe 957. The live check therefore gives limited evidence about behavior on circuits where an adaptive continuation improves the incumbent. Full versus fixed averaged about $-0.015\%$ at either worker count. Three circuits tied. On \pkg{arbiter}, fixed recipe 1382 reduced area at the same reported delay as the feedback winner (Appendix Table~\ref{tab:livecircuits}).

\begin{table}[htbp]
\caption{Descriptive observations on the shared WSL2 host. Each timing is the mean of four single invocations, one per circuit at the stated worker count. Wall time includes dispatch and verification. CPU time sums ABC and client CPU time. Valid/attempted pools worker settings for the four-attempt policies. The expert reference ran only with one worker.}
\label{tab:live}\centering\small\setlength{\tabcolsep}{5pt}\begin{tabular}{@{}lcrrrr@{}}
\toprule
& & \multicolumn{2}{c}{One worker} & \multicolumn{2}{c}{Four workers}\\
\cmidrule(lr){3-4}\cmidrule(l){5-6}
Policy & Valid/attempted & Wall (s) & CPU (s) & Wall (s) & CPU (s)\\
\midrule
Fixed portfolio & 32/32 & 2.569 & 2.513 & 1.194 & 4.289\\
Product-only feedback & 32/32 & 2.734 & 2.688 & 1.599 & 3.061\\
Full feedback & 32/32 & 2.593 & 2.542 & 1.437 & 2.762\\
Expert \pkg{resyn2} & 4/4 & 0.543 & 0.536 & --- & ---\\
\bottomrule
\end{tabular}

\end{table}

Table~\ref{tab:live} records the elapsed and CPU time of the completed invocations. Each policy, circuit and worker setting contributed a single observation. Differences between cells may reflect the selected recipes, their parallel scheduling and activity on the shared host. The four-circuit averages summarize these observations. The design supplies no within-setting estimate of timing variance or separate elapsed-time estimates for dispatch and equivalence checking.

\section{Discussion}
The fixed portfolio had the smallest observed mean oracle gap in the archive. The product-only comparison asks a narrower question about the same retrieval rule: what changes when distance also depends on the balance between area and delay? Adding that coordinate changed the final recipe pair on eight designs and improved one final implementation. Its value for other selectors remains open.

The archive intervals summarize 12 group means from 23 held-out circuits in one purposively assembled collection. Grouping related designs reduces the influence of families with many variants, but the provenance screen cannot establish independent ancestry across groups. Additional variants can refine a family mean while leaving the independent group count unchanged. A broader test would freeze the selector and evaluate it on a new bank of independently sourced design groups outside OpenABC-D, with group membership and comparisons specified before observing outcomes.

The four EPFL circuits establish feasibility for the recorded toolchain and library. Their single-invocation wall and CPU measurements are descriptive observations on this host. Estimating run-to-run variability would require repeated invocations on dedicated cores, with counterbalanced policy order and separate instrumentation for dispatch, synthesis and verification. Such repetitions address timing precision within a setting. Evidence about transfer across circuit families requires independent design groups.

\subsection*{Conclusion}
For this four-attempt selector, both co-primary ADP comparisons are inconclusive at the prespecified $\pm1\%$ margin. The observed fixed-portfolio lead applies to the evaluated archive bank. Mapped ADP measures area and delay at technology mapping. It does not cover power, post-route timing, or silicon performance.

\subsection*{Author contributions}
Zixin Jia developed the adaptive selection algorithm and conducted the ablation studies.
Chengzhu Zhang implemented the Berkeley ABC synthesis prototype and ran the live synthesis and equivalence checks.

\FloatBarrier
\begingroup
\small
\setlength{\bibsep}{2pt plus 1pt}
\bibliographystyle{unsrtnat}
\bibliography{references}
\endgroup

\clearpage
\appendix
\section{Reproducibility and circuit grouping}\label{app:split}
The accompanying reproduction package includes the frozen protocol, executable companion, query traces, group effects, run logs and source hashes.\ifdefempty{\artifacturl}{}{ The \href{\artifacturl}{public artifact record} provides the package.} The \pkg{README.md} gives the build, validation and execution commands. The released traces record each attempt's area and delay as well as the current winner. All 3,680 charged lookups matched the frozen source extract, and the validator checked the 23 oracle minima over all 1,500 recipes per design. The live validator checked each attempt's record and the ABC log of every valid result.

For the split, order eligible group IDs by the raw SHA-256 digest of the UTF-8 prefix \pkg{OpenABC-20261127|} followed by the case-sensitive ID, and assign the first 12 to the test bank. The AES and I2C development groups are ineligible. Table~\ref{tab:split} specifies all group memberships. Initial graph counts are taken before any recipe transformations. The primary intervals use one paired mean per held-out group (12 means, 11 degrees of freedom). The external EPFL runs do not enter these intervals.

\begin{table}[htbp]
\caption{Frozen split. Braces collect designs in a single group. An ID listed as a singleton is its own group. The group label I2C refers to design \pkg{i2c}.}
\label{tab:split}\centering\small
\begin{tabularx}{\linewidth}{@{}>{\raggedright\arraybackslash}p{.17\linewidth}>{\raggedright\arraybackslash}X@{}}
\toprule
Partition & Circuit groups and design IDs\\
\midrule
Training\newline 11 groups\newline 19 designs &
AES $\{$\pkg{aes}, \pkg{aes\_ncsu}, \pkg{aes\_secworks}, \pkg{aes\_xcrypt}$\}$.\newline
OR1200 $\{$\pkg{or1200}, \pkg{or1200\_cpu}, \pkg{or1200\_fpu}, \pkg{or1200\_multmac}, \pkg{fpu}$\}$. SPI $\{$\pkg{simple\_spi}, \pkg{spi}$\}$.\newline
Singleton groups comprise I2C, \pkg{ac97\_ctrl}, \pkg{bp\_be}, \pkg{des3\_area}, \pkg{jpeg}, \pkg{mem\_ctrl}, \pkg{pci}, \pkg{vga\_lcd}.\\
\addlinespace[3pt]
Held out\newline 12 groups\newline 23 designs &
Filters $\{$\pkg{fir}, \pkg{iir}$\}$. ISCAS89 $\{$\pkg{s35932}, \pkg{s38417}, \pkg{s38584}$\}$.\newline
PicoRV32 $\{$\pkg{picorv32\_large}, \pkg{picorv32\_small}, \pkg{picorv32\_typical}, \pkg{picosoc}$\}$.
Rocket $\{$\pkg{Rocket\_csr}, \pkg{Rocket\_full}, \pkg{Rocket\_muldiv}, \pkg{tinyRocket}$\}$.
Wishbone $\{$\pkg{wb\_dma}, \pkg{wb\_conmax}, \pkg{xbar}$\}$.\newline
Singleton groups comprise \pkg{dynamic\_node}, \pkg{ethernet}, \pkg{sasc}, \pkg{sha256}, \pkg{ss\_pcm}, \pkg{tv80}, \pkg{usb\_phy}.\\
\bottomrule
\end{tabularx}
\end{table}

\section{Baselines and numerical checks}\label{app:controls}
Structural retrieval uses $\log(1+z)$ of the initial AND-node count, primary inputs, primary outputs, longest path and inverted edges. It uses the training-only scaling and the three-distinct-group rule of the feedback selector, with the anchor as its prefix. TopK breaks mean-rank ties by recipe ID. Random search draws without replacement after the anchor. For replicate $j=0,\ldots,31$ on design $i$, the PCG64 seed is the unsigned big-endian integer formed by the first eight bytes of SHA-256 of the UTF-8 string \pkg{20261127|design|replicate}, with the case-sensitive design ID and decimal replicate inserted.

For the low-rank baseline, let $L_{ir}=\log Y_{ir}$. Center each recipe column by its training-weighted mean, multiply rows by $\sqrt{w_i}$, and take the first two right singular vectors. After the anchor, query the unused recipe with the largest squared norm of its two loadings. Fit two target coefficients by ridge regression on the two paid rows of the loading matrix (penalty $0.1$), add back the column means and choose the two unused recipes with lowest predicted log ratios. This control borrows the partial-observation idea from OBOE~\citep{oboe}. It shares the anchor and four calls with the other policies. The replay's ordinary-feedback label \pkg{QA} duplicates its full-feedback label \pkg{DA}, and its fixed-after-probe label \pkg{DF} duplicates the fixed policy \pkg{QF}. We verified both identities on the complete held-out traces.

\begin{table}[htbp]
\caption{Secondary mean oracle gaps (\%) by logical call count. Rows are ordered by the unrounded four-call gap. Means weight groups equally. These percentages use each design's best archived recipe as denominator.}
\label{tab:curves}\centering\small\begin{tabular}{@{}lrrrr@{}}
\toprule
Policy & 1 attempt & 2 attempts & 3 attempts & 4 attempts\\
\midrule
Fixed portfolio & 109.561 & 64.988 & 63.940 & 45.598\\
Structure-only retrieval & 109.561 & 69.440 & 60.994 & 46.841\\
TopK & 109.561 & 104.799 & 54.234 & 53.748\\
Low-rank selector & 109.561 & 61.533 & 57.954 & 53.751\\
Product-only feedback & 109.561 & 64.988 & 60.687 & 54.748\\
Full feedback & 109.561 & 64.988 & 61.444 & 55.460\\
Random search & 109.561 & 81.893 & 64.176 & 56.138\\
\bottomrule
\end{tabular}

\end{table}

\subsection{Sensitivity to the held-out group mix}\label{app:sens}
Using PCG64 seed 20261127, we resampled 12 whole group means with replacement 20,000 times and used the 1.25th and 98.75th percentiles. In the omission analysis, each of the 12 groups was left out in turn and the mean recomputed over the other 11. Neither calculation refits the selector. Table~\ref{tab:sensitivity} reports the results alongside practical block wins, ties and losses. The omission ranges give the smallest and largest means obtained over the 12 choices of group to exclude.
\begin{table}[htbp]
\caption{Sensitivity of the two full-feedback contrasts. W/T/L counts group effects above $+1\%$, within $[-1,+1]\%$ or below $-1\%$, respectively. Bootstrap columns are 97.5\% percentile intervals.}
\label{tab:sensitivity}\centering\small\begin{tabular}{@{}lrrc@{}}
\toprule
Comparator & Bootstrap CI (\%) & Omission range (\%) & W/T/L\\
\midrule
Fixed portfolio & $[-17.77,+1.02]$ & $[-7.82,-3.37]$ & 2/7/3\\
Product-only feedback & $[-2.47,0.00]$ & $[-0.89,-0.21]$ & 0/9/3\\
\bottomrule
\end{tabular}

\end{table}

\section{Reproducing the live measurements}\label{app:run}
The study used NumPy 2.3.5 with Windows CPython 3.12.14 for replay and Linux CPython 3.12.16 for live synthesis. The training recipe selection and numerical validation losses agreed in both environments. Publication tables and figures consume saved outputs and require no rerun of synthesis. The original execution used CPU resources throughout. Archive ADP in Eqs.~\eqref{eq:greedy} and~\eqref{eq:effect} uses the area and delay scales in the OpenABC-D extract. Table~\ref{tab:livecircuits} uses ABC's native printed area and delay for the pinned Nangate45 library. Live quality comparisons use only implementations measured in that flow. No conversion or pooling of absolute ADP across flows was performed.

The live runner used ABC revision \pkg{91e806ffb61a}~\citep{abc}, EPFL revision \pkg{8c832d5d07d8}~\citep{epfl}, and the Nangate45 typical Liberty file at OpenROAD-flow-scripts revision \pkg{d683bc7ea43b}~\citep{nangate}. The runner records full digests. Each process read the library and AIG, ran \pkg{strash}, applied the recipe, then ran \pkg{map} and \pkg{print\_stats}. After structural hashing and AIGER export, \pkg{cec -n -T 300} checked equivalence. The attempt timeout was 600\,s with five seconds of kill grace. The overlap screen compared input bytes among the external inputs and checked their primary input, primary output and AND-node counts against archive features.

For the live bank, let $t$ be the slowest development attempt in seconds. The live workload was 25 attempts per design. The full bank was admissible if $1.5\times100t\le64{,}800$\,s. The fallback bank of \pkg{priority} and \pkg{router} used $1.5\times50t$ against the same 18-hour budget. The gate excluded flagged inputs without replacement. A failed development gate or unaffordable fallback yielded an empty bank. After admission the runner reserved $4(600+5)=2{,}420$\,s before starting another policy.

The shared deployment fit took 0.005097\,s wall time and 0.005097 CPU-s, or about 5.10, 0.51 and 0.051\,ms per design when spread over 1, 10 or 100 designs. The diagnostic selection fit was a separate research cost of 0.144\,s wall time and 0.141 CPU-s. Neither live contrast yielded a positive mean gain, so we omit the proposed time cost per percentage point gained.

\begin{table}[htbp]
\caption{Best mapped implementations in the live run. Area and delay use the native ABC reports for the pinned cell library. The three four-attempt policies reproduced their own winning recipe and measurements at both worker counts. The expert ran once per circuit. The two feedback policies shared each winning recipe, so their common outcome appears once per circuit.}
\label{tab:livecircuits}\centering\small\renewcommand{\arraystretch}{0.93}\begin{tabular}{@{}llrrrr@{}}
\toprule
Circuit & Policy & Winner & Area & Delay & ADP/$10^6$\\
\midrule
\pkg{arbiter} & Fixed portfolio & 1382 & 6814.76 & 1336.16 & 9.105610\\
 & Both feedback policies & 957 & 6818.72 & 1336.16 & 9.110901\\
 & Expert \pkg{resyn2} & \pkg{resyn2} & 6814.76 & 1336.16 & 9.105610\\
\pkg{bar} & Fixed portfolio & 116 & 2149.15 & 236.04 & 0.507285\\
 & Both feedback policies & 116 & 2149.15 & 236.04 & 0.507285\\
 & Expert \pkg{resyn2} & \pkg{resyn2} & 2207.53 & 241.67 & 0.533494\\
\pkg{priority} & Fixed portfolio & 116 & 345.11 & 1361.63 & 0.469912\\
 & Both feedback policies & 116 & 345.11 & 1361.63 & 0.469912\\
 & Expert \pkg{resyn2} & \pkg{resyn2} & 600.95 & 3067.61 & 1.843480\\
\pkg{router} & Fixed portfolio & 957 & 122.19 & 291.19 & 0.035581\\
 & Both feedback policies & 957 & 122.19 & 291.19 & 0.035581\\
 & Expert \pkg{resyn2} & \pkg{resyn2} & 126.22 & 296.80 & 0.037462\\
\bottomrule
\end{tabular}

\end{table}

Table~\ref{tab:livetiming} gives each original timing. The saved logs identify ABC CPU time and client CPU time for each invocation. The client measurement includes orchestration work, and the ABC measurement includes mapping and equivalence checking. Neither component isolates a dispatch or verification overhead. Four-core affinity limited where the WSL2 processes could run. Windows could still schedule other work on the host. A reproduction check of the recipe choices and measurements is separate from this timing record.

\begin{table}[H]
\caption{One timing observation per circuit, policy and worker setting. Wall and total CPU are seconds for one invocation, including equivalence checking. Every four-attempt run had four valid calls and every expert run had one. A dash marks the unmeasured expert setting.}
\label{tab:livetiming}\centering\small\renewcommand{\arraystretch}{0.93}\begin{tabular}{@{}llrrrr@{}}
\toprule
& & \multicolumn{2}{c}{One worker} & \multicolumn{2}{c}{Four workers}\\
\cmidrule(lr){3-4}\cmidrule(l){5-6}
Circuit & Policy & Wall (s) & CPU (s) & Wall (s) & CPU (s)\\
\midrule
\pkg{arbiter} & Fixed portfolio & 7.225 & 7.151 & 3.934 & 14.228\\
 & Product-only feedback & 7.870 & 7.811 & 4.817 & 9.286\\
 & Full feedback & 7.334 & 7.270 & 4.045 & 7.875\\
 & Expert \pkg{resyn2} & 1.506 & 1.494 & --- & ---\\
\pkg{bar} & Fixed portfolio & 1.703 & 1.651 & 0.472 & 1.724\\
 & Product-only feedback & 1.774 & 1.730 & 0.892 & 1.712\\
 & Full feedback & 1.764 & 1.720 & 0.962 & 1.833\\
 & Expert \pkg{resyn2} & 0.368 & 0.363 & --- & ---\\
\pkg{priority} & Fixed portfolio & 0.806 & 0.760 & 0.222 & 0.742\\
 & Product-only feedback & 0.750 & 0.720 & 0.392 & 0.723\\
 & Full feedback & 0.777 & 0.720 & 0.457 & 0.826\\
 & Expert \pkg{resyn2} & 0.164 & 0.153 & --- & ---\\
\pkg{router} & Fixed portfolio & 0.541 & 0.490 & 0.146 & 0.462\\
 & Product-only feedback & 0.542 & 0.490 & 0.294 & 0.524\\
 & Full feedback & 0.496 & 0.460 & 0.285 & 0.513\\
 & Expert \pkg{resyn2} & 0.135 & 0.133 & --- & ---\\
\bottomrule
\end{tabular}

\end{table}

\end{document}